\documentclass[twocolumn]{aastex631}

\DeclareUnicodeCharacter{2212}{-}

\usepackage{nicefrac}
\usepackage{amssymb}
\usepackage{latexsym}
\usepackage{amsmath, mathrsfs, bm}
\usepackage{url}
\usepackage{cases}
\usepackage{color}
\usepackage{graphicx}
\usepackage{grffile}
\usepackage{float}
\usepackage{soul}
\usepackage{enumerate}
\usepackage{multirow}
\usepackage{threeparttable}
\usepackage{xspace}
\usepackage{times}
\usepackage{etoolbox}
\usepackage{tikz}
\usetikzlibrary{arrows.meta,positioning}

\definecolor{wienerblue}{HTML}{0072B2}
\definecolor{wienerfill}{HTML}{EEF6FB}

\begin{document}

\title{Reconstructing the Unseen Cosmic Web for Precision Gravitational-Wave Cosmology}

\author[0009-0003-8111-0470]{Ji-Yu Song}
\affiliation{Key Laboratory of Cosmology and Astrophysics (Liaoning Province) \& Department of Physics, College of Sciences, Northeastern University, Shenyang 110819, China}

\author[0000-0002-6029-1933]{Xin Zhang}
\affiliation{Key Laboratory of Cosmology and Astrophysics (Liaoning Province) \& Department of Physics, College of Sciences, Northeastern University, Shenyang 110819, China}
\affiliation{Key Laboratory of Data Analytics and Optimization for Smart Industry (Ministry of Education), Northeastern University, Shenyang 110819, China}
\affiliation{National Frontiers Science Center for Industrial Intelligence and Systems Optimization, Northeastern University, Shenyang 110819, China}

\correspondingauthor{Xin Zhang}
\email{zhangxin@mail.neu.edu.cn}

\begin{abstract}

We introduce ``cosmic-web sirens,'' a new class of standard sirens that take redshifts from the three-dimensional cosmic web. Standard dark-siren analyses model uncataloged galaxies as a uniform background, losing this structure. We recover it by Wiener filtering the observed galaxies. With 302 GWTC-6.0 dark sirens and GLADE+, DES-Y6, and DESI DR1, we measure $H_0$ to $14\%$, $11\%$ tighter than the LVK dark-siren baseline and $6\%$ tighter than uniform completion of these catalogs. Paired with Stage-IV galaxy surveys, post-O5 GW detectors can reach below $2\%$ on $H_0$, enough to arbitrate the Hubble tension.

\end{abstract}


\section{Introduction}

Gravitational-wave (GW) standard sirens provide absolute luminosity-distance measurements calibrated by general relativity alone \citep{Schutz:1986gp,Holz:2005df} and offer an independent test of the more than $5\sigma$ Hubble tension between cosmic microwave background (CMB) and local distance-ladder determinations of the Hubble constant $H_0$ \citep{Planck:2018vyg, Riess:2021jrx,Song:2025ddm,Xiong:2026piv,Qi:2026bmy}. At higher redshifts, standard sirens can also probe evolving dark energy suggested by recent baryon acoustic oscillation measurements \citep{DESI:2025zgx, Song:2025bio,Li:2026asg,Zhang:2026zbs}. Because GW waveforms do not directly determine source redshifts, constraining cosmic expansion requires additional redshift information. For bright sirens such as GW170817, an electromagnetic counterpart identifies the host galaxy and yields a direct redshift \citep{LIGOScientific:2017adf}, but such counterparts are rare. In the sixth Gravitational-Wave Transient Catalog (GWTC-6.0) of the LIGO-Virgo-KAGRA (LVK) Collaboration, 302 of the 303 compact-binary events, mostly binary black holes (BBHs), lack electromagnetic counterparts and are analyzed as dark sirens \citep{DelPozzo:2011vcw, DES:2019ccw, LIGOScientific:2026pwh}.

Following \citet{Schutz:1986gp}, dark-siren analyses infer redshifts statistically by treating cataloged galaxies within each GW localization volume as candidate hosts \citep{MacLeod:2007jd, Petiteau:2011we, DelPozzo:2011vcw, Nishizawa:2016ood}. Beyond the local Universe, galaxy catalogs become increasingly incomplete, and standard uniform completion models uncataloged galaxies as a spatially homogeneous background \citep{Chen:2017rfc,LIGOScientific:2018gmd,Gray:2019ksv}. Because a homogeneous background ignores the spatial clustering of uncataloged galaxies, catalog redshift constraints weaken at higher redshifts where completeness is low. Cosmological inference then relies primarily on spectral sirens, which extract redshift information from structures in the source-frame BBH mass distribution \citep{Ezquiaga:2022zkx}. However, astrophysical population parameters are degenerate with cosmological parameters, and redshift evolution of the mass distribution can degrade or bias spectral-siren constraints \citep{Mastrogiovanni:2021wsd,Mukherjee:2021rtw,Pierra:2023deu}.

Even when incomplete, galaxy catalogs trace large-scale structure and allow reconstruction of the continuous three-dimensional density field \citep{Zaroubi:1994mx, Kitaura:2007pe, Jasche:2012kq}. In GW cosmology, cross-correlation methods exploit galaxy clustering through two-point statistics between GW events and galaxies \citep{Oguri:2016dgk, Mukherjee:2020hyn, Song:2026tdy}, without reconstructing host redshift priors for individual events. Within the event-level dark-siren likelihood, recent catalog-completion methods model clustering via voxel count variance \citep{Dalang:2023ehp, Dalang:2024gfk}, stochastic galaxy repopulation \citep{Barbieri:2026fdy}, or Bayesian forward field reconstruction \citep{Leyde:2024tov, Leyde:2025rzk}. However, one-point count variance neglects spatial correlations between neighboring voxels, stochastic repopulation requires averaging over many discrete catalog realizations to suppress Monte Carlo noise, and forward field sampling is computationally expensive to couple with joint cosmological and population inference on large GW catalogs.

In this Letter, we introduce ``cosmic-web sirens,'' which infer source redshifts from the three-dimensional cosmic web. We reconstruct the matter density field and its uncertainty from cataloged galaxies with Wiener filtering, and map both into the number density of uncataloged galaxies through a lognormal model \citep{Zaroubi:1994mx, Coles:1991if}. The result is a closed-form completion that preserves spatial correlations across neighboring voxels and along each line of sight, adds no realization noise, and is fast enough for joint inference across a full GW catalog. A bias parameter $b_{\rm out}$ describes how strongly uncataloged galaxies trace the cosmic web, and we infer it jointly with cosmological and compact-binary population parameters. At $b_{\rm out} = 0$ the model reduces to uniform completion. Applying this framework to 302 GWTC-6.0 dark sirens combined with the GLADE+, DES-Y6, and DESI DR1 catalogs \citep{Dalya:2021ewn, DES:2025key, DESI:2025fxa}, we resolve void and wall redshift anchors in well-localized events and tighten $H_0$ constraints over uniform completion. Using N-body simulations, we show that cosmic-web completion yields substantial gains once localization volumes fall below $10^6~{\rm Mpc}^3$, enabling post-O5 detector networks paired with Stage-IV spectroscopic surveys to reach sub-$2\%$ precision on $H_0$ and maintain precise cosmological constraints even when the BBH mass distribution evolves with redshift.

\section{Methodology}
\label{sec:methodology}

\textbf{Cosmic-web siren framework.} We infer cosmological parameters $\boldsymbol{\theta}_{\rm c}$, compact-binary population parameters $\boldsymbol{\Lambda}$, and the uncataloged-galaxy bias $b_{\rm out}$ jointly with the standard hierarchical dark-siren likelihood, which corrects for GW selection effects with simulated injections \citep{Gray:2023wgj, Mastrogiovanni:2023emh}. We vary $H_0$ at fixed $\Omega_{{\rm m},0}$, or free $\Omega_{{\rm m},0}$, $w$, or $w_0$ and $w_a$ in flat $\Lambda$CDM, $w$CDM, and CPL models \citep{Chevallier:2000qy, Linder:2002et}. Galaxy catalogs enter this likelihood only through the host prior on redshift $z$ and sky direction $\hat{\Omega}$,
\begin{equation}
\label{eq:host_split}
\begin{aligned}
&p_{\rm host}(z, \hat{\Omega} \mid \boldsymbol{\theta}_{\rm c}, b_{\rm out}, \boldsymbol{\Lambda}) \propto \frac{R(z \mid \boldsymbol{\Lambda})}{1+z} \frac{{\rm d}V_c}{{\rm d}z} \\
&\quad \times \Big[ \tilde{n}_{\rm cat}(z, \hat{\Omega}) + \big(1 - f_{\rm comp}(z, \hat{\Omega})\big)\, \tilde{n}_{\rm out}(z, \hat{\Omega} \mid b_{\rm out}) \Big],
\end{aligned}
\end{equation}
where $R(z \mid \boldsymbol{\Lambda})$ is the source-frame merger rate density, $(1+z)^{-1}$ accounts for cosmic time dilation, ${\rm d}V_c/{\rm d}z$ is the differential comoving volume, and the overall normalization cancels between the event likelihoods and the selection function. Inside the brackets, $\tilde{n}_{\rm cat}(z, \hat{\Omega})$ is the luminosity-weighted comoving density of cataloged galaxies divided by the cosmic mean density inferred from the galaxy luminosity function, so its expected value equals the local catalog completeness $f_{\rm comp}(z, \hat{\Omega})$. The term $\tilde{n}_{\rm out}(z, \hat{\Omega} \mid b_{\rm out})$ is the relative density of uncataloged galaxies normalized to unit sky mean in each redshift shell, so that the bracketed sum has unit cosmic mean. Standard dark-siren analyses assume that uncataloged galaxies are distributed uniformly in comoving volume, which corresponds to $\tilde{n}_{\rm out} = 1$.

\textbf{Reconstructing the cosmic web.} We estimate the three-dimensional matter overdensity field from the observed galaxies of each survey. We divide each survey volume into equal-area sky pixels and thin redshift shells down to $\Delta z = 0.005$ that resolve individual walls and voids along the line of sight, and compute the completeness-corrected galaxy overdensity in each voxel. Using the fiducial Planck 2018 matter power spectrum \citep{Planck:2018vyg}, we first measure each survey's linear galaxy bias from its angular power spectrum, and then apply three-dimensional Wiener filtering \citep{Zaroubi:1994mx, Kitaura:2007pe} across neighboring voxels to separate large-scale clustering from local shot noise. For every voxel, the filter returns the minimum-variance matter overdensity estimate $\hat{\delta}_{\rm m}(z, \hat{\Omega})$ and its reconstruction error variance $\sigma_{\rm err}^2(z, \hat{\Omega})$. It preserves walls and voids where clustering exceeds shot noise and smoothly damps $\hat{\delta}_{\rm m}$ toward zero on noisy small scales or outside survey masks, where $\sigma_{\rm err}^2$ approaches the prior matter variance $\sigma_{\rm prior}^2(z)$. Because the fiducial power spectrum sets only the spatial smoothing kernel, its amplitude cancels in the measured galaxy bias, and wall and void redshifts are anchored by the observed large-scale galaxy distribution, this step introduces no external cosmological prior.

\textbf{Completing catalogs with the cosmic web.} Uncataloged galaxies trace the same matter field as the survey galaxies but can cluster differently, so we give them their own bias $b_{\rm out}$. We model the matter field as a lognormal transform of a Gaussian field \citep{Coles:1991if} and let the uncataloged-galaxy density scale as $(1 + \delta_{\rm m})^{b_{\rm out}}$, which stays positive in voids and reduces to linear bias on large scales. Averaging over the Gaussian reconstruction error gives
\begin{equation}
\label{eq:pout_closed}
\begin{aligned}
&\tilde{n}_{\rm out}(z, \hat{\Omega} \mid b_{\rm out}) = \frac{\big[1 + \hat{\delta}_{\rm m}(z, \hat{\Omega})\big]^{b_{\rm out}}}{Z_{\rm out}(z, b_{\rm out})} \\
&\qquad \times \exp\!\left[-\frac{1}{2}\, b_{\rm out}(b_{\rm out} - 1)\, \hat{\sigma}_g^2(z, \hat{\Omega})\right],
\end{aligned}
\end{equation}
where $Z_{\rm out}(z, b_{\rm out})$ normalizes $\tilde{n}_{\rm out}$ to unit sky mean in each shell, and $\hat{\sigma}_g^2 = \ln(1 + \sigma_{\rm prior}^2) - \ln(1 + \sigma_{\rm err}^2)$ is the part of the prior matter variance $\sigma_{\rm prior}^2(z)$ that the galaxies resolve. Equation~\eqref{eq:pout_closed} reduces exactly to uniform completion at $b_{\rm out} = 0$, so standard uniform completion is a special case of our model. Outside survey masks or in shot-noise-dominated regions where $\hat{\delta}_{\rm m} \to 0$ and $\sigma_{\rm err}^2 \to \sigma_{\rm prior}^2$ so that $\hat{\sigma}_g^2 \to 0$, Eq.~\eqref{eq:pout_closed} smoothly approaches unity. Being analytic, it adds no Monte Carlo noise and allows fast joint sampling of $b_{\rm out}$ with all other parameters. We adopt a uniform prior $b_{\rm out} \in [0, 3]$ and let the GW data decide how strongly uncataloged galaxies follow the cosmic web.

\textbf{Data and simulations.} We analyze all $302$ GWTC-6.0 dark sirens with the official LVK posterior samples and sensitivity injections, and marginalize over the $22$-parameter FullPop-4.0 population model with the LVK priors \citep{LIGOScientific:2026pwh,LIGOScientific:2026bhc}. We combine GLADE+, DES-Y6, and the DESI DR1 bright galaxy survey (BGS) and luminous red galaxy (LRG) samples, which together reach $z = 1.1$. Each voxel uses the catalog with the highest completeness, and DESI completeness includes fiber assignment. To validate our method on realistic nonlinear clustering and to forecast future runs, we build mock catalogs and GW events from the \texttt{MICECAT v2.0} N-body lightcone, which includes peculiar velocities and ray-traced weak lensing \citep{Fosalba:2013wxa, Crocce:2013vda, Fosalba:2013mra}. We construct two mock galaxy-catalog configurations matching either the four-catalog combination used above or a wide-field Stage-IV spectroscopic survey. We also simulate future GW detections from two years of the four-detector O5 network (O5-HLVK) and one year of the five-detector post-O5 A\# network with LIGO-India (A\#-HLVKI). All details are given in the Supplemental Material.

\section{Results}
\label{sec:results}

\begin{figure*}[t]
\centering
\includegraphics[width=\textwidth]{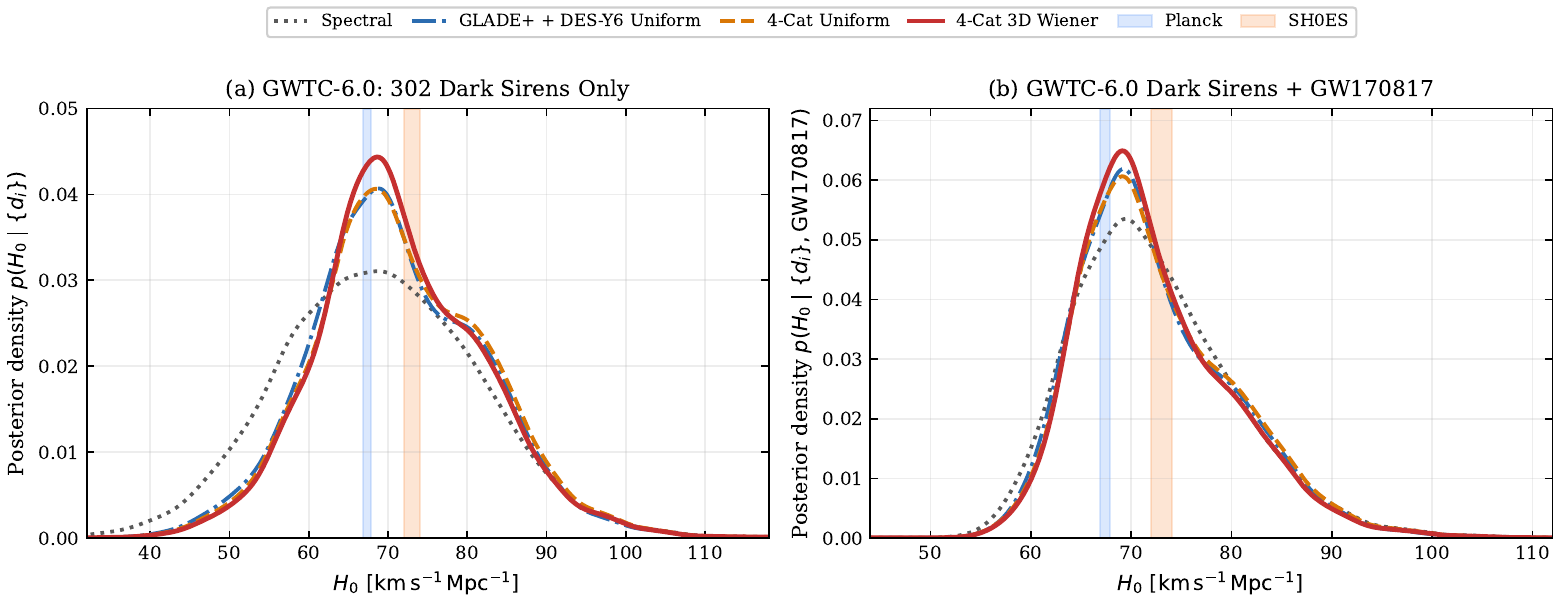}
\caption{Posteriors on $H_0$ from $302$ GWTC-6.0 dark sirens at fixed $\Omega_{{\rm m},0} = 0.3065$, marginalized over all population parameters. Panel~(a) uses dark sirens alone and panel~(b) adds GW170817. Curves show spectral sirens, uniform completion with GLADE+ and DES-Y6, uniform completion with all four catalogs, and cosmic-web completion with all four catalogs. Shaded bands mark the Planck 2018 and SH0ES $1\sigma$ intervals.}
\label{fig:gwtc6_h0}
\end{figure*}

\textbf{Measuring $H_0$ with GWTC-6.0.} Figure~\ref{fig:gwtc6_h0} shows the $H_0$ posteriors inferred at fixed $\Omega_{{\rm m},0} = 0.3065$ after marginalizing over all $22$ FullPop-4.0 population parameters. Under uniform completion, our single-catalog analyses reproduce the official LVK GWTC-6.0 measurements \citep{LIGOScientific:2026pwh}. For the $302$ GWTC-6.0 dark sirens alone in Fig.~\ref{fig:gwtc6_h0}(a), spectral sirens give $H_0 = 68.7^{+12.6}_{-12.1}~{\rm km}~{\rm s}^{-1}~{\rm Mpc}^{-1}$, corresponding to $18.0\%$ precision. Combining these $302$ dark sirens with GLADE+ and DES-Y6 under uniform completion improves the $H_0$ precision to $15.2\%$. Further adding DESI DR1 BGS and LRG under uniform completion reaches $15.1\%$ precision, almost unchanged because the homogeneous background dilutes the large-scale density contrasts traced by DESI. Applying cosmic-web completion to all four galaxy catalogs and marginalizing over $b_{\rm out}$ gives $H_0 = 70.4^{+11.7}_{-8.4}~{\rm km}~{\rm s}^{-1}~{\rm Mpc}^{-1}$ at $14.3\%$ precision. Compared with uniform-completion analyses of the same $302$ dark sirens, this four-catalog cosmic-web measurement reduces the $H_0$ uncertainty by $5.8\%$ relative to the same four catalogs, $11.2\%$ relative to the official LVK DES baseline, and $4.4\%$ relative to the official LVK GLADE+ result \citep{LIGOScientific:2026pwh}. In Fig.~\ref{fig:gwtc6_h0}(b), combining the $302$ GWTC-6.0 dark sirens and four-catalog cosmic-web completion with the bright siren GW170817 \citep{LIGOScientific:2017adf} yields $H_0 = 70.8^{+9.2}_{-5.4}~{\rm km}~{\rm s}^{-1}~{\rm Mpc}^{-1}$ at $10.3\%$ precision, $5.6\%$ tighter than four-catalog uniform completion combined with GW170817.

The uncataloged-galaxy bias is $b_{\rm out} = 0.46^{+0.66}_{-0.37}$, with a $90\%$ upper limit of $1.70$. The Bayes factor $\ln\mathcal{B}_{\rm Wiener/Uniform} = -1.45$ shows no statistical preference yet for $b_{\rm out} > 0$ in GWTC-6.0. To test whether the $H_0$ tightening depends on physical alignment with the cosmic web, we repeat the inference after rotating all event positions in right ascension in $35$ steps of $10^\circ$. Breaking the spatial alignment with the galaxy distribution introduces no systematic shift in $H_0$ and yields no average narrowing relative to uniform completion, although individual rotated skies can still tighten $H_0$ by chance. Splitting $b_{\rm out}$ by redshift, varying the DESI fiber-assignment weights, or using equal galaxy weights leaves the $H_0$ constraint nearly unchanged. When $\Omega_{{\rm m},0}$, $w$, or $w_0$ and $w_a$ vary without external priors in flat $\Lambda$CDM, $w$CDM, and CPL, current GWTC-6.0 data do not constrain these background parameters beyond their priors. Even so, cosmic-web completion tightens the inferred expansion history $H(z)$ for $z \le 1.1$ relative to spectral sirens and yields a modest gain over uniform completion, as detailed in the Supplemental Material alongside our robustness tests.

\begin{figure*}[t]
\centering
\includegraphics[width=\textwidth]{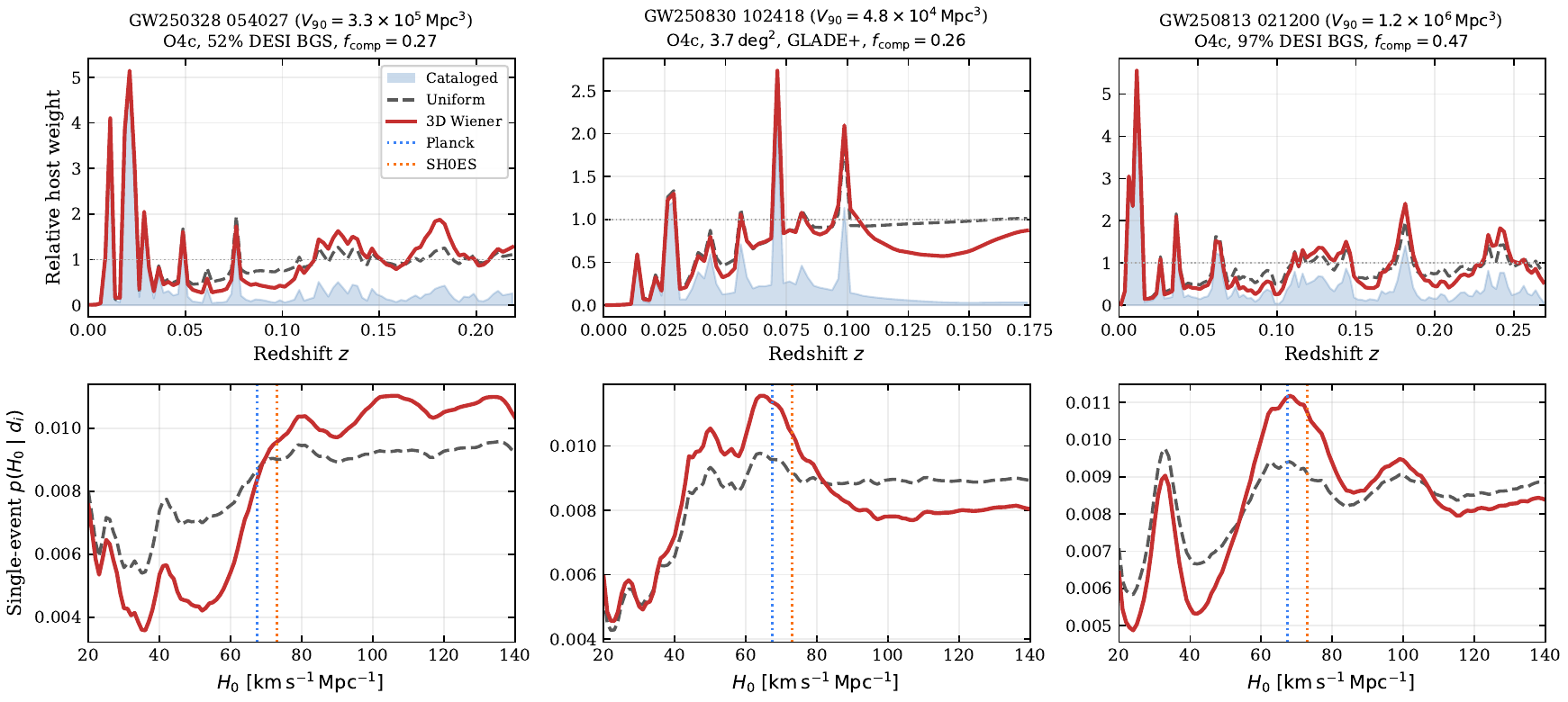}
\caption{Cosmic-web redshift anchors for GW250328\_054027, GW250830\_102418, and GW250813\_021200, from left to right. The top row shows the relative host weight along the line of sight for cataloged galaxies, uniform completion, and cosmic-web completion at $b_{\rm out} = 1.5$. The bottom row shows the single-event likelihood $p(H_0 \mid d_i)$ at median population parameters. Dotted lines mark the Planck 2018 and SH0ES values.}
\label{fig:gwtc6_golden}
\end{figure*}

\textbf{Cosmic-web anchors in single events.} Figure~\ref{fig:gwtc6_golden} shows how the cosmic web acts on individual detections. We rank all events by how much cosmic-web completion changes their single-event likelihood. The three leading events are O4c detections with $V_{90} \lesssim 10^6~{\rm Mpc}^3$ and completeness between $0.26$ and $0.47$. From left to right, GW250328\_054027 ranks first in the whole catalog, where a reconstructed void at $z = 0.05$ to $0.11$ and walls at $z = 0.12$ to $0.19$ triple its likelihood modulation and suppress $H_0$ below $60~{\rm km}~{\rm s}^{-1}~{\rm Mpc}^{-1}$. GW250830\_102418 is the best-localized GW event to date, with $\Omega_{90} = 3.7~{\rm deg}^2$ and $V_{90} = 4.8 \times 10^4~{\rm Mpc}^3$ inside GLADE+. Uniform completion fills an uncataloged void at $z = 0.11$ to $0.15$ with a flat background and leaves the likelihood nearly flat above $75~{\rm km}~{\rm s}^{-1}~{\rm Mpc}^{-1}$, whereas cosmic-web completion restores this void and two walls near $z = 0.072$ and $0.099$, producing a clear peak near $68~{\rm km}~{\rm s}^{-1}~{\rm Mpc}^{-1}$. For GW250813\_021200, with $97\%$ of its sky area in DESI BGS, cosmic-web completion likewise sharpens a broad uniform-completion likelihood into a peak near $68~{\rm km}~{\rm s}^{-1}~{\rm Mpc}^{-1}$. Catalogs miss half to three quarters of the galaxy luminosity in these localization volumes, yet the reconstructed web still anchors their redshifts.

\begin{figure*}[t]
\centering
\includegraphics[width=\textwidth]{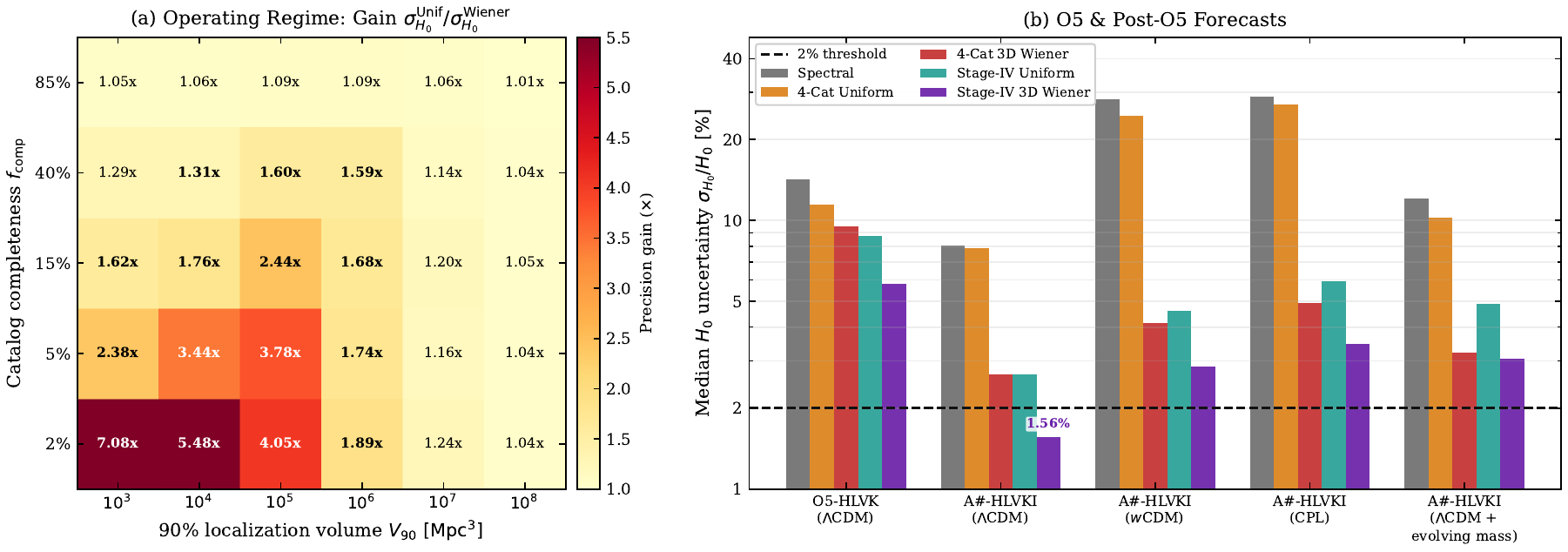}
\caption{Results from \texttt{MICECAT v2.0} N-body simulations. Panel~(a) shows the gain $\sigma_{H_0}^{\rm Unif}/\sigma_{H_0}^{\rm Wiener}$ across localization volume $V_{90}$ and catalog completeness $f_{\rm comp}$. Panel~(b) shows median fractional $H_0$ uncertainties for two-year O5-HLVK and one-year A\#-HLVKI with all cosmological and population parameters free, in flat $\Lambda$CDM, $w$CDM, CPL, and $\Lambda$CDM with an evolving mass spectrum. The dashed line marks $2\%$.}
\label{fig:sim_forecasts}
\end{figure*}

\textbf{When cosmic-web sirens work.} To find the conditions under which the cosmic web helps, we scan the localization volume and catalog completeness in the \texttt{MICECAT v2.0} lightcone, as shown in Fig.~\ref{fig:sim_forecasts}(a). The gain over uniform completion reaches factors of $1.3$ to $7.1$ once $V_{90} \lesssim 10^6~{\rm Mpc}^3$, for completeness from $2\%$ to $40\%$ and redshift errors $\sigma_z/(1+z) \lesssim 0.01$. This threshold has a simple physical meaning. A volume of $10^6~{\rm Mpc}^3$ corresponds to a scale small enough to resolve individual galaxy walls and voids spanning tens of megaparsecs \citep{Pan:2011hx}, whereas larger volumes average these density contrasts away. Across $200$ mock realizations, probability-probability tests confirm unbiased $H_0$ recovery and accurate credible intervals with a Kolmogorov-Smirnov $p$-value of $0.98$. Even when true hosts trace halo mass while the inference assumes luminosity weighting \citep{Zhu:2023jti}, the free bias $b_{\rm out}$ absorbs the weighting mismatch and keeps $H_0$ unbiased, whereas uniform completion fails this calibration.

\textbf{Forecasts.} Upcoming detector networks will localize dozens to hundreds of dark sirens per year within $V_{90} < 10^6~{\rm Mpc}^3$. Figure~\ref{fig:sim_forecasts}(b) shows the forecasted constraint precisions of $H_0$ with uniform priors on cosmological and population model parameters. In two years of O5-HLVK under flat $\Lambda$CDM, cosmic-web completion improves $H_0$ precision over uniform completion from $11.5\%$ to $9.5\%$ with the four-catalog combination and from $8.8\%$ to $5.8\%$ with a Stage-IV spectroscopic survey, compared with $14.2\%$ for spectral sirens. In one year of A\#-HLVKI under flat $\Lambda$CDM, mass-redshift degeneracies hold spectral sirens and four-catalog uniform completion near $8\%$ on $H_0$, while cosmic-web completion reaches $2.7\%$ with the four-catalog combination and $1.6\%$ with a Stage-IV survey. Even with a Stage-IV survey, uniform completion remains at $2.7\%$, making cosmic-web completion with a Stage-IV survey the only case in our simulations to achieve better than $2\%$ precision on $H_0$. In $w$CDM, CPL, and $\Lambda$CDM with an evolving mass spectrum, spectral sirens and four-catalog uniform completion degrade to $25\%$--$29\%$ and $10\%$--$12\%$ on $H_0$. Cosmic-web completion breaks these degeneracies, holding $H_0$ uncertainties in A\#-HLVKI to $4.1\%$ in $w$CDM, $4.9\%$ in CPL, and $3.2\%$ under mass evolution with the four-catalog combination, and to $2.9\%$ to $3.5\%$ with a Stage-IV survey. These cosmic-web anchors also halve the uncertainties on $w$ and $w_0$ relative to uniform completion and determine the mass-evolution slope at $7\sigma$.

\section{Conclusions}
\label{sec:conclusions}

Cosmic-web sirens overcome a central limitation of standard dark-siren analyses, which assume that uncataloged galaxies are uniformly distributed in comoving volume. Even when a survey detects only bright galaxies or selected spectroscopic tracers, those observed galaxies trace the underlying large-scale structure and allow us to reconstruct the spatial density fluctuations of uncataloged galaxies. Replacing uniform completion with this analytical cosmic-web completion modifies only the out-of-catalog host prior and recovers the standard analysis at $b_{\rm out} = 0$. Applied to GWTC-6.0 dark sirens, our method yields a $14.3\%$ measurement of $H_0$, tighter than uniform completion of the same four catalogs. In the post-O5 era, cosmic-web sirens can achieve better than $2\%$ precision on $H_0$, preserving galaxy-wall and void redshift anchors at low catalog completeness where uniform completion dilutes large-scale structure and remaining effective when redshift evolution of the BBH mass distribution weakens spectral sirens.

Three considerations govern precision applications of this method. Radial shells must resolve walls of $20$ to $40~{\rm Mpc}$ with galaxy redshift uncertainties $\sigma_z/(1+z) \lesssim 0.01$, which motivates combining GW observations with Stage-IV spectroscopic surveys such as DESI, Euclid \citep{Euclid:2024yrr}, 4MOST \citep{Richard:2019dwt}, and CSST \citep{CSST:2025ssq,Song:2022siz,Du:2025odq}. A single bias $b_{\rm out}$ suffices at current precision, and larger samples can measure its redshift dependence and probe the environments of GW sources. Near $1\%$ precision, weak lensing must be marginalized, as shown in Sec.~\ref{sec:S_results}, and the reconstructed field could also be used to delens distant sirens. Cosmic-web sirens complement bright, spectral, and stochastic sirens \citep{LIGOScientific:2017adf, Ezquiaga:2022zkx, Cousins:2025bas} and can test modified GW propagation beyond general relativity \citep{Zhao:2018gwk,Finke:2021aom,Gong:2021jgg,Chen:2023wpj,Lin:2024pkr}. As deeper galaxy catalogs and better-localized GW detections become available, cosmic-web completion will provide geometric redshift anchors for dark sirens and help establish GW observations as a precision late-Universe cosmological probe \citep{Zhang:2019ylr,Jin:2025dvf,Zhao:2026uvn}.

\section*{Acknowledgments}
We thank Yichao Li for helpful discussions. This work was supported by the National Natural Science Foundation of China (Grant Nos.~12533001, 12473001, and 12575049), the National SKA Program of China (Grant Nos.~2022SKA0110200 and 2022SKA0110203), the China Manned Space Program (Grant No.~CMS-CSST-2025-A02), and the 111 Project (Grant No.~B16009). Gemini was used to assist with language editing, algebraic cross-checks, and code verification. All outputs were independently verified by the authors, who take full responsibility for the scientific content and conclusions of this work.

\bibliographystyle{aasjournal}
\bibliography{ref}

\clearpage
\appendix
\setcounter{section}{0}
\setcounter{equation}{0}
\setcounter{figure}{0}
\setcounter{table}{0}
\renewcommand{\thesection}{S\arabic{section}}
\renewcommand{\theequation}{S\arabic{equation}}
\renewcommand{\thefigure}{S\arabic{figure}}
\renewcommand{\thetable}{S\arabic{table}}
\renewcommand{\theHsection}{S\arabic{section}}
\renewcommand{\theHequation}{S\arabic{equation}}
\renewcommand{\theHfigure}{S\arabic{figure}}
\renewcommand{\theHtable}{S\arabic{table}}

\begin{center}
{\large\bf Supplemental Material}
\end{center}

This Supplemental Material describes how we compute the cosmic-web siren posterior and provides extended results. Section~\ref{sec:S_like} gives the hierarchical likelihood and its Monte Carlo evaluation. Section~\ref{sec:S_wiener} describes the three-dimensional Wiener reconstruction of the matter field. Section~\ref{sec:S_lognormal} derives the closed-form completion of Eq.~\eqref{eq:pout_closed}. Section~\ref{sec:S_catalogs} describes the galaxy catalogs and their completeness. Section~\ref{sec:S_data} describes the GWTC-6.0 analysis, the N-body mock analysis, and the sky-rotation null test. Section~\ref{sec:S_results} presents additional results and robustness checks.

\section{Hierarchical Likelihood}
\label{sec:S_like}

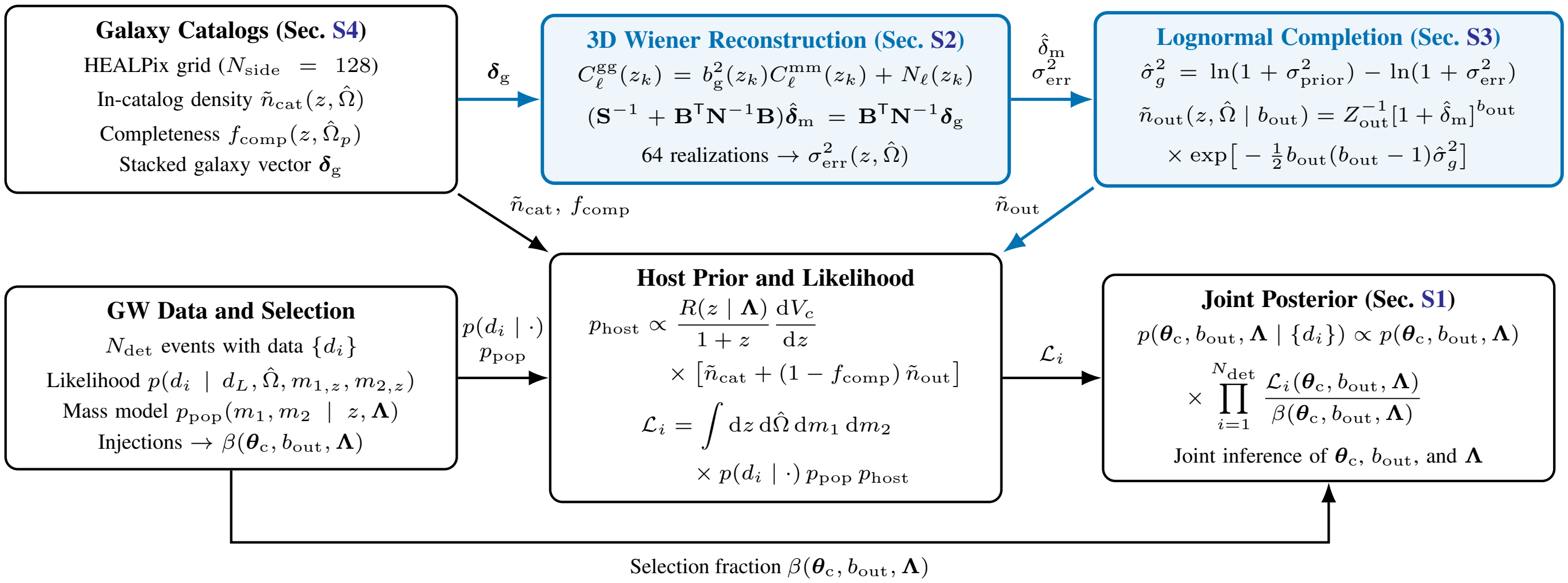
\begin{figure*}[t]
\centering
\scriptsize
\begin{tikzpicture}[
    >=Latex,
    node distance=0.95cm and 0.95cm,
    every node/.style={align=center},
    block/.style={draw=black, rounded corners=4pt, thick, fill=white, inner sep=5pt, text width=0.268\textwidth},
    innov/.style={draw=wienerblue, rounded corners=4pt, line width=1.1pt, fill=wienerfill, inner sep=5pt, text width=0.278\textwidth},
    line/.style={->, thick, draw=black},
    bline/.style={->, line width=1.0pt, draw=wienerblue}
]
\node[block] (gal) {
{\footnotesize\bf Galaxy Catalogs (Sec.~\ref{sec:S_catalogs})}\\[3pt]
HEALPix grid ($N_{\rm side}=128$)\\[2pt]
In-catalog density $\tilde{n}_{\rm cat}(z,\hat{\Omega})$\\[2pt]
Completeness $f_{\rm comp}(z,\hat{\Omega}_p)$\\[2pt]
Stacked galaxy vector $\boldsymbol{\delta}_{\rm g}$
};
\node[innov, right=of gal] (wiener) {
{\footnotesize\bf \textcolor{wienerblue}{3D Wiener Reconstruction (Sec.~\ref{sec:S_wiener})}}\\[3pt]
$C_\ell^{\rm gg}(z_k) = b_{\rm g}^2(z_k) C_\ell^{\rm mm}(z_k) + N_\ell(z_k)$\\[3pt]
$(\mathbf{S}^{-1} + \mathbf{B}^{\mathsf{T}}\mathbf{N}^{-1}\mathbf{B})\hat{\boldsymbol{\delta}}_{\rm m} = \mathbf{B}^{\mathsf{T}}\mathbf{N}^{-1}\boldsymbol{\delta}_{\rm g}$\\[3pt]
64 realizations $\rightarrow$ $\sigma_{\rm err}^2(z,\hat{\Omega})$
};
\node[innov, right=of wiener] (logn) {
{\footnotesize\bf \textcolor{wienerblue}{Lognormal Completion (Sec.~\ref{sec:S_lognormal})}}\\[3pt]
$\hat{\sigma}_g^2 = \ln(1+\sigma_{\rm prior}^2) - \ln(1+\sigma_{\rm err}^2)$\\[3pt]
$\begin{aligned}
&\tilde{n}_{\rm out}(z,\hat{\Omega}\mid b_{\rm out}) = Z_{\rm out}^{-1}[1+\hat{\delta}_{\rm m}]^{b_{\rm out}} \\
&\quad \times \exp\!\big[-\tfrac{1}{2}b_{\rm out}(b_{\rm out}-1)\hat{\sigma}_g^2\big]
\end{aligned}$
};
\node[block, below=1.05cm of gal] (gw) {
{\footnotesize\bf GW Data and Selection}\\[3pt]
$N_{\rm det}$ events with data $\{d_i\}$\\[2pt]
Likelihood $p(d_i\mid d_L,\hat{\Omega},m_{1,z},m_{2,z})$\\[2pt]
Mass model $p_{\rm pop}(m_1,m_2\mid z,\boldsymbol{\Lambda})$\\[2pt]
Injections $\rightarrow$ $\beta(\boldsymbol{\theta}_{\rm c},b_{\rm out},\boldsymbol{\Lambda})$
};
\node[block] (like) at (wiener |- gw) {
{\footnotesize\bf Host Prior and Likelihood}\\[3pt]
$\begin{aligned}
p_{\rm host} &\propto \frac{R(z\mid\boldsymbol{\Lambda})}{1+z}\frac{{\rm d}V_c}{{\rm d}z} \\
&\quad \times \big[\tilde{n}_{\rm cat} + (1 - f_{\rm comp})\,\tilde{n}_{\rm out}\big]
\end{aligned}$\\[4pt]
$\begin{aligned}
\mathcal{L}_i &= \int {\rm d}z\,{\rm d}\hat{\Omega}\,{\rm d}m_1\,{\rm d}m_2 \\
&\quad \times p(d_i\mid\cdot)\,p_{\rm pop}\,p_{\rm host}
\end{aligned}$
};
\node[block] (post) at (logn |- gw) {
{\footnotesize\bf Joint Posterior (Sec.~\ref{sec:S_like})}\\[3pt]
$\begin{aligned}
&p(\boldsymbol{\theta}_{\rm c},b_{\rm out},\boldsymbol{\Lambda}\mid\{d_i\}) \propto p(\boldsymbol{\theta}_{\rm c},b_{\rm out},\boldsymbol{\Lambda}) \\
&\qquad \times \prod_{i=1}^{N_{\rm det}} \frac{\mathcal{L}_i(\boldsymbol{\theta}_{\rm c},b_{\rm out},\boldsymbol{\Lambda})}{\beta(\boldsymbol{\theta}_{\rm c},b_{\rm out},\boldsymbol{\Lambda})}
\end{aligned}$\\[4pt]
Joint inference of $\boldsymbol{\theta}_{\rm c}$, $b_{\rm out}$, and $\boldsymbol{\Lambda}$
};
\draw[bline] (gal.east) -- node[above=2pt] {$\boldsymbol{\delta}_{\rm g}$} (wiener.west);
\draw[bline] (wiener.east) -- node[above=2pt] {$\hat{\delta}_{\rm m}$\\$\sigma_{\rm err}^2$} (logn.west);
\draw[line] (gal.south east) -- node[above right=-1pt] {$\tilde{n}_{\rm cat},\,f_{\rm comp}$} (like.north west);
\draw[bline] (logn.south west) -- node[above left=-1pt] {$\tilde{n}_{\rm out}$} (like.north east);
\draw[line] (gw.east) -- node[above=2pt] {$p(d_i\mid\cdot)$\\$p_{\rm pop}$} (like.west);
\draw[line] (like.east) -- node[above=2pt] {$\mathcal{L}_i$} (post.west);
\path (like.south) ++(0,-0.45) coordinate (botline);
\draw[line] (gw.south) -- (gw.south |- botline) -- node[below=2pt] {Selection fraction $\beta(\boldsymbol{\theta}_{\rm c}, b_{\rm out}, \boldsymbol{\Lambda})$} (post.south |- botline) -- (post.south);
\end{tikzpicture}
\caption{Flowchart of the cosmic-web siren calculation. Blue shaded boxes mark the two steps that differ from standard uniform completion, namely the three-dimensional Wiener reconstruction of the matter field and the analytical lognormal completion. Together they replace the uniform-completion value $\tilde{n}_{\rm out} = 1$ in Eq.~\eqref{eq:host_split}. All other steps follow the LVK analysis.}
\label{fig:S_flowchart}
\end{figure*}

Figure~\ref{fig:S_flowchart} summarizes the full calculation. Galaxy catalogs provide the relative cataloged-galaxy density $\tilde{n}_{\rm cat}$ and local completeness $f_{\rm comp}$. Three-dimensional Wiener filtering reconstructs the matter overdensity $\hat{\delta}_{\rm m}$ and its error variance $\sigma_{\rm err}^2$ from the observed galaxies, and the lognormal model maps both into the relative uncataloged-galaxy density $\tilde{n}_{\rm out}$. These terms form the host prior of Eq.~\eqref{eq:host_split}, which enters the standard hierarchical likelihood below.

For $N_{\rm det}$ independent GW detections with data $\{d_i\}$, the joint posterior of the cosmological parameters $\boldsymbol{\theta}_{\rm c}$, the uncataloged-galaxy bias $b_{\rm out}$, and the population parameters $\boldsymbol{\Lambda}$ reads \citep{Gray:2023wgj, Mastrogiovanni:2023emh}
\begin{equation}
\label{eq:S_post}
p(\boldsymbol{\theta}_{\rm c}, b_{\rm out}, \boldsymbol{\Lambda} \mid \{d_i\}) \propto p(\boldsymbol{\theta}_{\rm c}, b_{\rm out}, \boldsymbol{\Lambda}) \prod_{i=1}^{N_{\rm det}} \frac{\mathcal{L}_i(\boldsymbol{\theta}_{\rm c}, b_{\rm out}, \boldsymbol{\Lambda})}{\beta(\boldsymbol{\theta}_{\rm c}, b_{\rm out}, \boldsymbol{\Lambda})},
\end{equation}
where $p(\boldsymbol{\theta}_{\rm c}, b_{\rm out}, \boldsymbol{\Lambda})$ is the joint prior, $\mathcal{L}_i$ is the marginal likelihood of event $i$, and $\beta$ is the detectable fraction of sources. We have marginalized over the overall merger-rate amplitude with a log-uniform prior. The marginal likelihood of each event integrates over redshift $z$, sky direction $\hat{\Omega}$, and source-frame masses $m_1$ and $m_2$,
\begin{equation}
\label{eq:S_event}
\begin{aligned}
\mathcal{L}_i = \int {\rm d}z\,{\rm d}\hat{\Omega}\,{\rm d}m_1\,{\rm d}m_2\, &p(d_i \mid d_L, \hat{\Omega}, m_{1,z}, m_{2,z}) \\
&\times p_{\rm pop}(m_1, m_2 \mid z, \boldsymbol{\Lambda})\, p_{\rm host}(z, \hat{\Omega} \mid \boldsymbol{\theta}_{\rm c}, b_{\rm out}, \boldsymbol{\Lambda}),
\end{aligned}
\end{equation}
where $p(d_i \mid d_L, \hat{\Omega}, m_{1,z}, m_{2,z})$ is the GW data likelihood at luminosity distance $d_L = d_L(z, \boldsymbol{\theta}_{\rm c})$ and detector-frame masses $m_{1,z} = (1+z)m_1$ and $m_{2,z} = (1+z)m_2$, $p_{\rm pop}$ is the source-frame mass distribution, and $p_{\rm host}$ is the host prior of Eq.~\eqref{eq:host_split}. In baseline analyses $p_{\rm pop}$ does not depend on $z$. We keep its $z$ dependence only when testing mass-spectrum evolution.

We evaluate Eq.~\eqref{eq:S_event} by Monte Carlo over the $N_{{\rm s},i}$ parameter-estimation samples of event $i$,
\begin{equation}
\label{eq:S_event_mc}
\mathcal{L}_i \simeq \frac{1}{N_{{\rm s},i}} \sum_{k=1}^{N_{{\rm s},i}} \frac{p_{\rm pop}(m_{1,k}, m_{2,k} \mid z_k, \boldsymbol{\Lambda})\, p_{\rm host}(z_k, \hat{\Omega}_k \mid \boldsymbol{\theta}_{\rm c}, b_{\rm out}, \boldsymbol{\Lambda})}{\pi_{\rm PE}(d_{L,k}, m_{1,z,k}, m_{2,z,k})\, |\partial d_L / \partial z|_k\, (1+z_k)^2},
\end{equation}
where each sample $k$ is converted to $z_k$, $m_{1,k}$, and $m_{2,k}$ for a given $\boldsymbol{\theta}_{\rm c}$, $\pi_{\rm PE}$ is the parameter-estimation prior, and the factors $|\partial d_L/\partial z|$ and $(1+z)^2$ are the Jacobians from detector-frame to source-frame variables. The detectable fraction uses the same prior over simulated injections,
\begin{equation}
\label{eq:S_beta}
\beta \simeq \frac{1}{N_{\rm draw}} \sum_{j \in {\rm det}} \frac{p_{\rm pop}(m_{1,j}, m_{2,j} \mid z_j, \boldsymbol{\Lambda})\, p_{\rm host}(z_j, \hat{\Omega}_j \mid \boldsymbol{\theta}_{\rm c}, b_{\rm out}, \boldsymbol{\Lambda})}{p_{\rm draw}(z_j, \hat{\Omega}_j, m_{1,j}, m_{2,j})},
\end{equation}
where $N_{\rm draw}$ is the total number of injections, the sum runs over detected injections $j$, and $p_{\rm draw}$ is the injection distribution written in the same variables. We require the effective number of injections $N_{\rm eff}^{\rm inj} = (\sum_j w_j)^2 / \sum_j w_j^2$ to exceed $4 N_{\rm det}$, where $w_j$ is the summand of Eq.~\eqref{eq:S_beta}.

For single-parameter $H_0$ inference on GWTC-6.0, we vary $\boldsymbol{\theta}_{\rm c} = \{H_0\}$ at fixed $\Omega_{{\rm m},0} = 0.3065$ in flat $\Lambda$CDM. For multi-parameter expansion-history analyses and future forecasts, we sample $\boldsymbol{\theta}_{\rm c} = \{H_0, \Omega_{{\rm m},0}\}$ in flat $\Lambda$CDM, $\{H_0, \Omega_{{\rm m},0}, w\}$ in flat $w$CDM, and $\{H_0, \Omega_{{\rm m},0}, w_0, w_a\}$ in flat CPL with $w(z) = w_0 + w_a z/(1+z)$.

\section{Three-Dimensional Wiener Reconstruction}
\label{sec:S_wiener}

We reconstruct the matter overdensity field separately for each survey. We divide the redshift range of the survey into $N_{\rm sh}$ spherical shells of width $\Delta z$, indexed by $k = 1, \dots, N_{\rm sh}$ with centers $z_k$, on a HEALPix grid with $N_{\rm side} = 128$ \citep{Gorski:2004by, Zonca:2019vzt}. The grid has $N_{\rm pix} = 196{,}608$ equal-area pixels of $0.21~{\rm deg}^2$, giving $N_{\rm vox} = N_{\rm sh} N_{\rm pix}$ voxels. Table~\ref{tab:S_catalogs} lists the shells of each catalog. In spectroscopic surveys, $\Delta z$ is small enough to resolve walls and voids but large enough to keep shot noise low. In photometric surveys, $\Delta z$ is comparable to the photometric redshift error, and we convolve each shell window $W_k(z)$ with a Gaussian kernel matching the median redshift error, so that radial scatter enters the cross-shell covariance. In each covered voxel we divide the observed galaxy count by the local completeness and form the count overdensity $\delta_{\rm g}(z_k, \hat{\Omega}_p)$. Stacking all shells gives a data vector $\boldsymbol{\delta}_{\rm g}$ of length $N_{\rm vox}$, set to zero outside the survey mask.

On large scales the data relate to the true matter overdensity vector $\boldsymbol{\delta}_{\rm m}$ through $\boldsymbol{\delta}_{\rm g} = \mathbf{B}\boldsymbol{\delta}_{\rm m} + \mathbf{n}$, where $\mathbf{B}$ is the linear galaxy bias matrix and $\mathbf{n}$ is Poisson shot noise. For a zero-mean Gaussian prior on $\boldsymbol{\delta}_{\rm m}$, the Wiener filter gives the minimum-variance linear estimate $\hat{\boldsymbol{\delta}}_{\rm m}$ as the solution of \citep{Zaroubi:1994mx}
\begin{equation}
\label{eq:S_wiener}
\left(\mathbf{S}^{-1} + \mathbf{B}^{\mathsf{T}} \mathbf{N}^{-1} \mathbf{B}\right) \hat{\boldsymbol{\delta}}_{\rm m} = \mathbf{B}^{\mathsf{T}} \mathbf{N}^{-1} \boldsymbol{\delta}_{\rm g},
\end{equation}
where $\mathbf{S} = \langle \boldsymbol{\delta}_{\rm m}\boldsymbol{\delta}_{\rm m}^{\mathsf{T}} \rangle$ is the prior matter covariance, $\mathbf{N}^{-1}$ is the diagonal inverse shot-noise covariance matrix with diagonal entries set to zero outside the survey mask, and $\hat{\boldsymbol{\delta}}_{\rm m}$ collects the reconstructed voxel overdensities $\hat{\delta}_{\rm m}(z_k, \hat{\Omega}_p)$. All matrices have dimension $N_{\rm vox} \times N_{\rm vox}$. The filter keeps walls and voids on scales where clustering exceeds shot noise and smoothly suppresses $\hat{\delta}_{\rm m}$ toward zero on noisy small scales.

The bias matrix $\mathbf{B}$ is diagonal in pixel space. Its entries in shell $k$ equal the linear galaxy bias $b_{\rm g}(z_k)$, which we measure from the galaxy angular power spectrum,
\begin{equation}
\label{eq:S_cl}
C_\ell^{\rm gg}(z_k) = b_{\rm g}^2(z_k)\, C_\ell^{\rm mm}(z_k) + N_\ell(z_k),
\end{equation}
where $C_\ell^{\rm gg}(z_k)$ is the measured galaxy angular power spectrum at multipole $\ell$, $C_\ell^{\rm mm}(z_k)$ is the linear matter angular power spectrum for Planck 2018 parameters \citep{Planck:2018vyg}, and $N_\ell(z_k)$ is the Poisson shot-noise spectrum. We fit $b_{\rm g}(z_k)$ over comoving wavenumbers from $0.02$ to $0.25~h\,{\rm Mpc}^{-1}$. Because the fit is done in redshift space, $b_{\rm g}(z_k)$ also absorbs the linear Kaiser boost of each shell. Inside the mask, the diagonal entries of $\mathbf{N}^{-1}$ are proportional to the expected effective observed galaxy count per voxel. By statistical isotropy, $\mathbf{S}$ is block diagonal in spherical-harmonic space up to $\ell_{\max} = 256$, with one $N_{\rm sh} \times N_{\rm sh}$ block per multipole that holds the auto-shell and cross-shell spectra $C_\ell^{\rm mm}(z_k, z_{k'})$ projected onto the windows $W_k(z)$ and $W_{k'}(z)$. Because the amplitude of $C_\ell^{\rm mm}$ cancels in the product $b_{\rm g}^2(z_k) C_\ell^{\rm mm}(z_k)$ within the filter and at linear order any overall rescaling of $\hat{\delta}_{\rm m}$ is absorbed by the free bias $b_{\rm out}$, the fiducial Planck 2018 spectrum sets only the spatial shape of the smoothing kernel and introduces no external prior on $\boldsymbol{\theta}_{\rm c}$.

We solve Eq.~\eqref{eq:S_wiener} with preconditioned conjugate gradients. We apply $\mathbf{B}$ and $\mathbf{N}^{-1}$ in pixel space and $\mathbf{S}^{-1}$ in harmonic space, so no dense $N_{\rm vox} \times N_{\rm vox}$ matrix is ever formed. The reconstruction error variance $\sigma_{\rm err}^2(z_k, \hat{\Omega}_p)$ is the diagonal of $(\mathbf{S}^{-1} + \mathbf{B}^{\mathsf{T}} \mathbf{N}^{-1} \mathbf{B})^{-1}$. This inverse is too large to compute directly, so we apply the same solver to 64 unconstrained synthetic Gaussian realizations drawn from $\mathbf{S}$ and $\mathbf{N}$ under the same mask. We take $\sigma_{\rm err}^2$ as the variance of the difference between each realization and its reconstruction. Outside the mask and in shot-noise-limited shells, $\sigma_{\rm err}^2$ approaches the prior variance and the reconstruction carries no information.

Two checks support this reconstruction. In N-body mocks, narrowing the radial shells from $107~{\rm Mpc}$ to $21~{\rm Mpc}$ raises the correlation between the reconstructed and true matter fields from $0.44$ to $0.78$. On real data, independently reconstructed fields from GLADE+, DES-Y6, and DESI BGS correlate with coefficients up to $0.78$ where the surveys overlap.

\section{Lognormal Completion}
\label{sec:S_lognormal}

We now derive Eq.~\eqref{eq:pout_closed}. We describe the matter density with a lognormal model \citep{Coles:1991if},
\begin{equation}
\label{eq:S_lognormal_m}
1 + \delta_{\rm m}(z, \hat{\Omega}) = \exp\!\left[g(z, \hat{\Omega}) - \frac{1}{2}\sigma_g^2(z)\right],
\end{equation}
where $g(z, \hat{\Omega})$ is a zero-mean Gaussian latent field and $\sigma_g^2(z) = \ln[1 + \sigma_{\rm prior}^2(z)]$ is its variance, with $\sigma_{\rm prior}^2(z)$ the prior voxel matter variance obtained by interpolating the diagonal $\sum_{\ell=1}^{\ell_{\max}} (2\ell + 1) C_\ell^{\rm mm}(z_k) / (4\pi)$ of $\mathbf{S}$. This form keeps the density positive and gives $\langle 1 + \delta_{\rm m} \rangle = 1$.

The Wiener filter divides out the bias $b_{\rm g}$ of the survey tracers. Uncataloged galaxies need their own bias $b_{\rm out}$, because they can cluster differently from the tracers. In flux-limited surveys $b_{\rm out}$ is close to $b_{\rm g}$, but in color-selected samples such as DESI LRG it is much smaller. We let the uncataloged galaxies follow the same latent field,
\begin{equation}
\label{eq:S_lognormal_out}
1 + \delta_{\rm out}(z, \hat{\Omega}) = \exp\!\left[b_{\rm out}\, g(z, \hat{\Omega}) - \frac{1}{2} b_{\rm out}^2 \sigma_g^2(z)\right],
\end{equation}
where $\delta_{\rm out}$ is the uncataloged-galaxy overdensity. Equation~\eqref{eq:S_lognormal_out} is proportional to $(1 + \delta_{\rm m})^{b_{\rm out}}$, reduces to $1 + b_{\rm out}\delta_{\rm m}$ at linear order, stays positive in voids, and has unit mean.

Given the galaxy catalogs $\mathcal{D}_{\rm gal}$, we approximate the latent field in each voxel as Gaussian with mean $\mu_g$ and variance $\sigma_{g,{\rm err}}^2 = \min\{\ln(1 + \sigma_{\rm err}^2),\, \sigma_g^2\}$, so the variance resolved by the galaxies is $\hat{\sigma}_g^2 = \sigma_g^2 - \sigma_{g,{\rm err}}^2 \ge 0$. Requiring the conditional mean of $1 + \delta_{\rm m}$ to equal the Wiener estimate $1 + \hat{\delta}_{\rm m}$ fixes $\mu_g = \ln(1 + \hat{\delta}_{\rm m}) + \hat{\sigma}_g^2/2$. The Gaussian integral $\mathbb{E}[e^{b g}] = \exp(b\mu_g + b^2\sigma_{g,{\rm err}}^2/2)$ then gives the conditional mean of Eq.~\eqref{eq:S_lognormal_out},
\begin{equation}
\label{eq:S_condmean}
\begin{aligned}
\mathbb{E}[1 + \delta_{\rm out} \mid \mathcal{D}_{\rm gal}] &= \exp\!\left[b_{\rm out}\mu_g + \tfrac{1}{2}b_{\rm out}^2\sigma_{g,{\rm err}}^2 - \tfrac{1}{2}b_{\rm out}^2\sigma_g^2\right] \\
&= \big[1 + \hat{\delta}_{\rm m}\big]^{b_{\rm out}} \exp\!\left[-\tfrac{1}{2}b_{\rm out}(b_{\rm out} - 1)\hat{\sigma}_g^2\right],
\end{aligned}
\end{equation}
where all quantities are evaluated in the voxel $(z, \hat{\Omega})$. Normalizing Eq.~\eqref{eq:S_condmean} to unit sky mean over each shell gives Eq.~\eqref{eq:pout_closed}.

Equation~\eqref{eq:S_condmean} reduces to unity at $b_{\rm out} = 0$ and to the linear conditional mean $1 + \hat{\delta}_{\rm m}$ at $b_{\rm out} = 1$. It returns to unity wherever $\hat{\delta}_{\rm m} \to 0$ and $\hat{\sigma}_g^2 \to 0$, such as outside survey masks. It grows only as a power law in dense regions and stays positive in voids. We floor $1 + \hat{\delta}_{\rm m}$ at $0.05$ in extreme voids. Using the linear Wiener error for $\sigma_{g,{\rm err}}^2$ holds on the quasi-linear scales set by $\ell_{\max} = 256$, and the N-body tests in the main text confirm unbiased results on nonlinear structure.

\section{Galaxy Catalogs and Completeness}
\label{sec:S_catalogs}

We combine four catalogs with complementary sky coverage and depth, namely all-sky GLADE+ \citep{Dalya:2021ewn}, southern photometric DES-Y6 \citep{DES:2025key}, and the spectroscopic DESI DR1 BGS and LRG samples \citep{DESI:2025fxa}. Table~\ref{tab:S_catalogs} summarizes their properties. BGS and LRG together cover $z \le 1.10$, which contains all localizable GWTC-6.0 events. We omit DESI emission-line galaxies and quasars, because their rest-frame luminosity completeness is poorly known and low-density quasars carry high shot noise on the scale of galaxy walls.

\begin{table*}[t]
\centering
\caption{The four galaxy catalogs, with selection band, redshift range, active sky area, Schechter parameters $(M^* - 5\log_{10}h,\, \alpha)$, $K$-correction for observed galaxies and for the threshold $M_{\rm thr}$, and the number $N_{\rm sh}$ and width $\Delta z$ of the Wiener shells.}
\label{tab:S_catalogs}
\setlength{\tabcolsep}{5pt}
\renewcommand{\arraystretch}{1.2}
\begin{tabular}{lcccccc}
\hline\hline
Catalog & Selection & Redshift & Area & Schechter & $K(z)$ & Shells \\
 & & Range & (${\rm deg}^2$) & $(M^* - 5\log_{10}h,\, \alpha)$ & (Galaxies / $M_{\rm thr}$) & $N_{\rm sh}\, (\Delta z)$ \\
\hline
GLADE+ & $K_s$, flux-limited & $[0,\, 0.50]^{\rm a}$ & 37,201 & $(-23.39,\, -1.09)$ & $-6\log_{10}(1+z)$ / same & 35 (0.010) \\
DES-Y6 & $r$, flux-limited & $[0.05,\, 0.35]$ & 5,169 & $(-20.90,\, -1.01)$ & Color-dependent / omitted & 15 (0.020) \\
DESI DR1 BGS & $r < 19.5$, spec-$z$ & $[0.01,\, 0.40]$ & 8,906 & $(-20.90,\, -1.01)$ & Color-dependent / omitted & 19 $(0.020)^{\rm b}$ \\
DESI DR1 LRG & Color-selected, spec-$z$ & $[0.40,\, 1.10]$ & 7,885 & Empirical & Cross-band / empirical & 28 (0.025) \\
\hline\hline
\end{tabular}
\begin{flushleft}
\footnotesize
$^{\rm a}$ The Wiener reconstruction covers $z \in [0.005, 0.355]$, where rising shot noise smoothly suppresses $\hat{\delta}_{\rm m}$ at high redshift.\\
$^{\rm b}$ The highest BGS shell spans $z \in [0.37, 0.40]$ with $\Delta z = 0.030$.
\end{flushleft}
\end{table*}

In each pixel $\hat{\Omega}_p$, the apparent magnitude limit $m_{\rm thr}(\hat{\Omega}_p)$ sets the absolute magnitude limit \citep{Gray:2021sew}
\begin{equation}
\label{eq:S_mthr}
M_{\rm thr}(z, \hat{\Omega}_p) = m_{\rm thr}(\hat{\Omega}_p) - 5\log_{10}\!\left(\frac{d_L}{\rm Mpc}\right) - 25 - K(z),
\end{equation}
where $d_L$ is the luminosity distance and $K(z)$ is the $K$-correction. The flux completeness is the fraction of luminosity-weighted galaxies brighter than this limit,
\begin{equation}
\label{eq:S_fflux}
f_{\rm flux}(z, \hat{\Omega}_p) = \frac{\int_{M_{\min}}^{M_{\rm thr}(z, \hat{\Omega}_p)} \phi(M)\, L(M)^{\epsilon}\, {\rm d}M}{\int_{M_{\min}}^{M_{\max}} \phi(M)\, L(M)^{\epsilon}\, {\rm d}M},
\end{equation}
where $\phi(M)$ is the rest-frame Schechter luminosity function \citep{Schechter:1976iz} with the parameters of Table~\ref{tab:S_catalogs}, $L(M)$ is the luminosity at absolute magnitude $M$, $\epsilon$ is the luminosity weighting exponent, and $M_{\rm thr}$ is clipped to the official LVK integration bounds $(M_{\min} - 5\log_{10}h,\, M_{\max} - 5\log_{10}h) = (-27.0,\, -19.0)$ in $K_s$ band and $(-24.29,\, -16.33)$ in $r$ band. We follow the LVK baseline with $\epsilon = 1$ \citep{Kochanek:2000im, McMahon:2026nhi, LIGOScientific:2026pwh}. In $\tilde{n}_{\rm cat}$, each galaxy contributes $L^\epsilon$ times a Gaussian redshift kernel. The kernel width combines the redshift error of the galaxy with the peculiar-velocity uncertainty, and GLADE+ uses CMB-frame peculiar-velocity corrections at low redshift. We normalize $\tilde{n}_{\rm cat}$ by the cosmic mean luminosity density integrated from $\phi(M)$ times ${\rm d}V_c/{\rm d}z$, so the bracket in Eq.~\eqref{eq:host_split} has unit cosmic mean while preserving radial density fluctuations.

In GLADE+ we apply $K(z) = -6\log_{10}(1+z)$ to both catalog galaxies and $M_{\rm thr}$. In DES-Y6 and DESI BGS we follow LVK, applying color-dependent $K$-corrections to observed galaxies and omitting $K(z)$ in $M_{\rm thr}$, because the Schechter parameters are calibrated under this definition. The Hubble constant cancels in $M_{\rm thr} - M^*$ through the term $-5\log_{10}h$. Evaluating $f_{\rm comp}$ at fiducial background parameters shifts $1 - f_{\rm comp}$ by less than $2\%$ when $\Omega_{{\rm m},0}$ and $w(z)$ vary in real-data fits, whereas simulated multi-parameter forecasts recompute distances dynamically. DES-Y6 stays over $99\%$ complete up to $z = 0.35$. The observed luminosity density of DESI BGS matches the predicted completeness within $7\%$ from $z = 0.15$ to $0.39$.

DESI LRG uses color cuts with no single magnitude limit, so we calibrate its target-selection flux completeness $f_{\rm flux}(z)$ empirically before applying pixel fiber completeness in Eq.~\eqref{eq:S_fcomp_spec}. DES-Y6 stays over $93\%$ complete in the $r$ band up to $z = 0.56$. In the $1{,}079~{\rm deg}^2$ DES-DESI overlap from $z = 0.42$ to $0.56$, we take the ratio of fiber-completeness-corrected LRG luminosity to completeness-corrected DES-Y6 luminosity as $f_{\rm flux}(z)$, and extend it to $z = 1.10$ by scaling with the fiber-corrected LRG number density $n_{\rm LRG}(z)$. After multiplying by the coverage and fiber completeness, a cross-match with the 35-band COSMOS2020 catalog \citep{Weaver:2021obz} reproduces the resulting $f_{\rm comp}(z)$ within $6\%$ in shape from $z = 0.40$ to $0.80$ and within $2$ percentage points up to $z = 1.10$. This changes the out-of-catalog weight $1 - f_{\rm comp} > 94\%$ by at most $2\%$.

DESI assigns fibers to only part of its targets on each pass. Nearly half of the DR1 footprint has a single pass, with a fiber-assignment fraction near $38\%$. We therefore write the completeness of DESI as
\begin{equation}
\label{eq:S_fcomp_spec}
f_{\rm comp}(z, \hat{\Omega}_p) = f_{\rm cov}(\hat{\Omega}_p)\, f_{\rm fib}(\hat{\Omega}_p)\, f_{\rm flux}(z, \hat{\Omega}_p),
\end{equation}
where $f_{\rm cov}$ is the sky-coverage fraction of the pixel, $f_{\rm fib}$ is the fiber-assignment completeness, and $f_{\rm flux}$ is the flux completeness of Eq.~\eqref{eq:S_fflux}. In the Wiener reconstruction we weight galaxies by their inverse assignment probability, so the density field stays unbiased across regions with different pass counts. In $\tilde{n}_{\rm cat}$ we keep galaxies unweighted and account for missing fibers through $f_{\rm comp}$. This is valid because our $27.5'$ pixels are much larger than the $1.5'$ fiber patrol radius. To avoid double counting, each voxel uses the single catalog with the highest $f_{\rm comp}$.

\begin{figure*}[t]
\centering
\includegraphics[width=\textwidth]{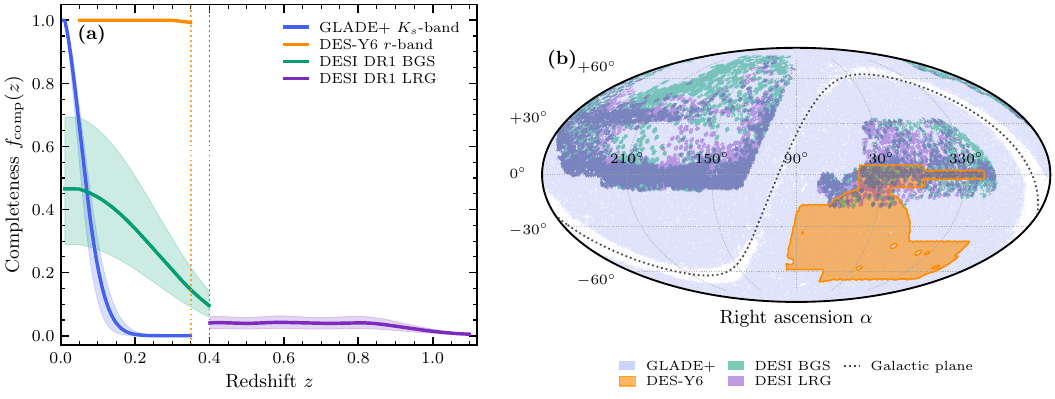}
\caption{Completeness and sky coverage of the four galaxy catalogs. Panel~(a) shows the median pixel completeness $f_{\rm comp}(z)$ and the $68\%$ sky-variation band of GLADE+, DES-Y6, DESI DR1 BGS, and DESI DR1 LRG. Vertical dotted lines mark the DES-Y6 upper cut at $z = 0.35$ and the LRG lower boundary at $z = 0.40$. Panel~(b) shows the footprints in an equatorial Mollweide projection centered at $\alpha = 90^\circ$, with the Galactic plane as a dotted curve.}
\label{fig:S_coverage}
\end{figure*}

\section{Data, Simulations, and Null Test}
\label{sec:S_data}

\subsection{GWTC-6.0 analysis}

We use all $302$ GWTC-6.0 dark sirens from O1 to O4c with inverse false alarm rate above $4~{\rm yr}$, excluding GW170817 \citep{LIGOScientific:2026pwh}. We use the official LVK parameter-estimation samples, with \texttt{IMRPhenomXPHM-SpinTaylor} for O4 events, and all $1{,}862{,}839$ detected sensitivity injections from O1 to O4c to evaluate Eq.~\eqref{eq:S_beta}. We place uniform priors on $H_0 \in [10, 200]~{\rm km}~{\rm s}^{-1}~{\rm Mpc}^{-1}$ and $b_{\rm out} \in [0, 3]$, and use the $22$-parameter FullPop-4.0 population model with the priors of Tables 7, 12, and 13 of \citet{LIGOScientific:2026pwh}. We fix $\Omega_{{\rm m},0} = 0.3065$ in baseline analyses. In extended analyses we use $\Omega_{{\rm m},0} \in [0, 1]$, $w \in [-3, 0]$, $w_0 \in [-3, 1]$, and $w_a \in [-3, 2]$ with $w_0 + w_a < 0$, all with uniform priors.

Galaxy catalogs change only $p_{\rm host}$. We therefore compute cosmic-web siren posteriors with our likelihood code by importance reweighting the official GWTC-6.0 spectral-siren posterior samples \citep{LIGOScientific:2026pwh}. Each sample $\boldsymbol{\theta} = \{\boldsymbol{\theta}_{\rm c}, \boldsymbol{\Lambda}\}$ receives the weight
\begin{equation}
\label{eq:S_reweight}
w(\boldsymbol{\theta}, b_{\rm out}) = \prod_{i=1}^{N_{\rm det}} \frac{\mathcal{L}_i^{\rm web}(\boldsymbol{\theta}, b_{\rm out})}{\mathcal{L}_i^{\rm spec}(\boldsymbol{\theta})} \left[\frac{\beta^{\rm spec}(\boldsymbol{\theta})}{\beta^{\rm web}(\boldsymbol{\theta}, b_{\rm out})}\right]^{N_{\rm det}},
\end{equation}
where $\mathcal{L}_i^{\rm web}$ and $\beta^{\rm web}$ use the host prior of Eq.~\eqref{eq:host_split}, and $\mathcal{L}_i^{\rm spec}$ and $\beta^{\rm spec}$ use the catalog-free prior $R(z \mid \boldsymbol{\Lambda})(1+z)^{-1}{\rm d}V_c/{\rm d}z$. We evaluate the weights on a uniform $61$-point grid over $b_{\rm out} \in [0, 3]$ with step $\Delta b_{\rm out} = 0.05$ ($31$ points with $\Delta b_{\rm out} = 0.10$ in multi-parameter runs) and marginalize numerically via the trapezoidal rule. Uniform completion corresponds to $b_{\rm out} = 0$. All sums use double precision, and the effective sample efficiency stays above $80\%$. For fixed-$\Omega_{{\rm m},0}$ $H_0$ inference, we follow the official GWTC-6.0 baseline convention and combine the reweighted \texttt{icarogw} and \texttt{gwcosmo} sample sets at equal weight, whereas for flat $\Lambda$CDM and $w$CDM we reweight the official \texttt{icarogw} multi-parameter chains. No official chain exists for flat CPL, so we sample the $26$-dimensional spectral posterior with an ensemble MCMC sampler and reweight it in the same way. At fixed $w_a = 0$, our CPL likelihood matches the official $w$CDM evaluation within $0.01~{\rm km}~{\rm s}^{-1}~{\rm Mpc}^{-1}$ on $H_0$, and an independent $25$-dimensional ensemble MCMC run reproduces the official $w$CDM $H_0$ posterior within $0.06\sigma$. Because counterpart selection is not modeled together with GW selection, we keep GW170817 outside Eq.~\eqref{eq:S_post} and multiply our posterior by its bright-siren $H_0$ posterior \citep{LIGOScientific:2017adf, LIGOScientific:2026pwh}.

\subsection{N-body mock analysis}

We build all mock catalogs and GW events from the \texttt{MICECAT v2.0} lightcone hosted on CosmoHub \citep{Tallada:2020qmg}. It evolves a flat $\Lambda$CDM universe with $H_0 = 70.0~{\rm km}~{\rm s}^{-1}~{\rm Mpc}^{-1}$ and $\Omega_{{\rm m},0} = 0.25$, and contains $8.28 \times 10^7$ galaxies brighter than $r = 23.0$ from $z = 0.073$ to $1.25$. Each galaxy carries its peculiar velocity, host halo mass, and ray-traced weak-lensing convergence $\kappa$.

To map where Wiener completion helps, we use the native $5{,}157~{\rm deg}^2$ single octant, which has no tiling boundaries. We scan the $90\%$ localization volume $V_{90}$ from $10^3$ to $10^8~{\rm Mpc}^3$, the completeness $f_{\rm comp}$ from $0.02$ to $0.85$, and the galaxy redshift error $\sigma_z/(1+z)$ from $5 \times 10^{-4}$ to $0.05$. Incomplete catalogs are defined by apparent-magnitude flux cuts calibrated to match each target luminosity completeness $f_{\rm comp}$. At each grid point we draw $150$ hosts with probability proportional to $r$-band luminosity, assign each a Gaussian distance measurement around $(1 - \kappa)d_L$ with fractional error scaling as $V_{90}^{1/6}$ between $3.5\%$ and $20\%$ together with an isotropic Gaussian sky localization fixing the three-dimensional $90\%$ credible ellipsoid volume to $V_{90}$, and compare $H_0$ posteriors from the complete catalog, uniform completion, and Wiener completion over $50$ realizations. For calibration, we run $200$ realizations at $V_{90} = 10^5~{\rm Mpc}^3$ and $f_{\rm comp} = 0.15$. Hosts are drawn either by luminosity or by halo mass as $M_{\rm halo}^{0.8}$, and both cases are analyzed with the $\epsilon = 1$ luminosity-weighted likelihood. For each realization we record the posterior quantile of the true $H_0$ and test its distribution against uniformity with a Kolmogorov-Smirnov test.

For forecasts, we tile the full sky with octants and build two mock catalog configurations. The first reproduces the four-catalog combination of GLADE+, DES-Y6, and DESI DR1 BGS and LRG, matching their footprints, DES-Y6 photometric scatter $\sigma_z = 0.015(1+z)$, DESI BGS completeness using $r \le 19.8$ in un-$K$-corrected \texttt{MICECAT} synthetic $r$-band magnitudes coupled with the empirical DR1 fiber-assignment map to match the observed $r < 19.5$ BGS completeness profile, and the LRG selection of halos above $10^{13}~M_\odot$ subsampled to about $4\%$ completeness. The second models a wide-field Stage-IV spectroscopic survey at Galactic latitude $|b_{\rm gal}| \ge 20^\circ$, with completeness falling from $85\%$ at $z = 0.08$ to $5\%$ above $z = 0.60$. Spectroscopic tracers use Wiener shells of $\Delta z = 0.005$ below $z = 0.40$ and $\Delta z = 0.010$ from $z = 0.40$ to $0.85$, with $\Delta z = 0.025$ from $z = 0.85$ to $1.10$ for LRG, while mock photometric GLADE+ and DES-Y6 use $\Delta z = 0.010$ and $0.020$.

Event generation and inference use the same $14$-parameter BBH population model. It combines a power-law continuum with Gaussian peaks near $10~M_\odot$ and $34~M_\odot$, smooth mass tapers, power-law mass-ratio pairing, and the Madau-Dickinson merger rate $R(z \mid \boldsymbol{\Lambda}) \propto (1+z)^\gamma / \{1 + [(1+z)/(1+z_p)]^{\gamma+\kappa}\}$ normalized to $R(0.2) = 35~{\rm Gpc}^{-3}~{\rm yr}^{-1}$ \citep{Talbot:2018cva, Madau:2014bja, LIGOScientific:2026pwh}. To test mass-spectrum evolution, we scale the source-frame peak masses by $1 + \epsilon_m z/(1+z)$ with true $\epsilon_m = 0.20$ and infer $\epsilon_m \in [-0.5, 1.5]$ together with all other parameters.

We simulate two networks with an independent $70\%$ duty cycle per detector, requiring at least two active detectors and network signal-to-noise ratio $\rho_{\rm obs} \ge 12$. The four-detector O5-HLVK network observes for two years with binary neutron star ranges of $346$, $346$, $152$, and $80~{\rm Mpc}$ for LIGO Hanford, LIGO Livingston, Virgo, and KAGRA \citep{KAGRA:2013rdx}, giving about $1{,}296$ detections per realization. The five-detector post-O5 A\#-HLVKI network adds LIGO-India and observes for one year with ranges of $670~{\rm Mpc}$ for the three LIGO detectors, $273~{\rm Mpc}$ for Virgo, and $134~{\rm Mpc}$ for KAGRA, giving about $7{,}208$ detections per realization. For each binary we evaluate the \texttt{IMRPhenomXHM} waveform \citep{Garcia-Quiros:2020qpx} at the lensed distance $(1 - \kappa)d_L$. We draw sky and mass posteriors from nine-dimensional Fisher covariances coupled to exact two-polarization distance-inclination likelihoods. Independent injection pools satisfy $N_{\rm eff}^{\rm inj} > 4N_{\rm det}$. In the inference we marginalize over the lensing distribution $p(\kappa \mid z)$ \citep{Hirata:2010ba, Fosalba:2013mra} and sample the cosmological parameters, $b_{\rm out}$, and all population parameters jointly with MCMC.

\subsection{Sky-rotation null test}

To check that the real-data gain comes from true spatial alignment between GW events and the cosmic web, we rotate the sky positions of all $302$ events rigidly in right ascension by multiples of $10^\circ$, giving $35$ rotated skies. Each rotation keeps the localization shapes, distances, and declinations but places the events on unrelated structures. For each rotated sky we repeat the four-catalog uniform and cosmic-web analyses and record the shift in median $H_0$ and the change in the $68\%$ credible width. The distribution over rotated skies gives the gain expected by chance. Across the $35$ rotated skies, the difference in median $H_0$ between cosmic-web and uniform completion is $+1.3 \pm 2.9~{\rm km}~{\rm s}^{-1}~{\rm Mpc}^{-1}$, consistent with zero and with the unrotated value of $-0.45~{\rm km}~{\rm s}^{-1}~{\rm Mpc}^{-1}$. On average, cosmic-web completion broadens the $68\%$ credible interval by $1.7\% \pm 15.0\%$ on rotated skies, while $12$ of the $35$ rotations narrow the interval at least as much as the $5.8\%$ tightening on the true sky.

\section{Additional Results}
\label{sec:S_results}

\begin{figure*}[t]
\centering
\includegraphics[width=\textwidth]{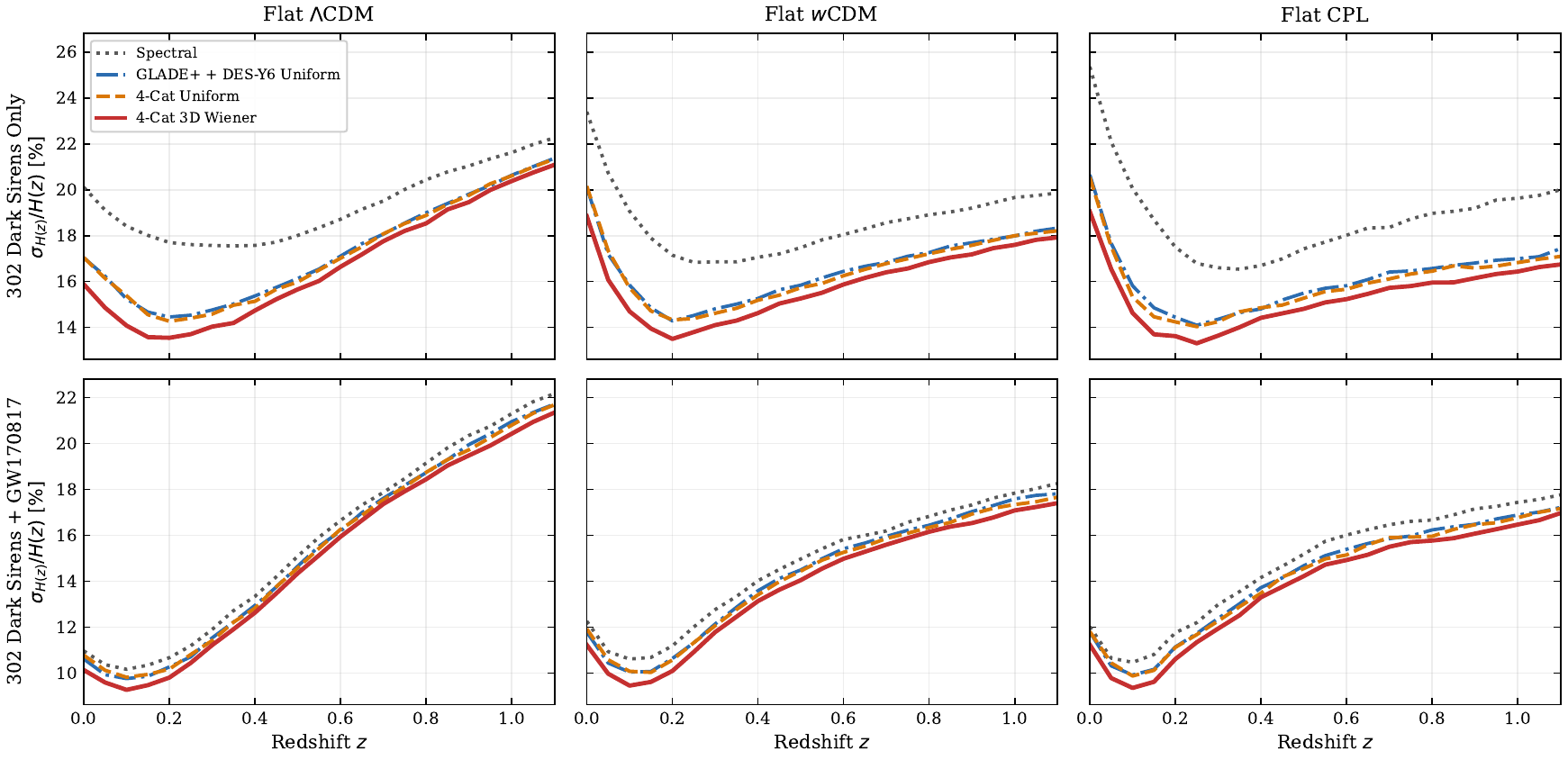}
\caption{Fractional uncertainty $\sigma_{H(z)}/H(z)$ from $302$ GWTC-6.0 dark sirens alone in the top row and combined with GW170817 in the bottom row, for flat $\Lambda$CDM, $w$CDM, and CPL, with $b_{\rm out}$ and all $22$ population parameters marginalized. Curves show spectral sirens, uniform completion with GLADE+ and DES-Y6, uniform completion with all four catalogs, and cosmic-web completion with all four catalogs.}
\label{fig:S_hz}
\end{figure*}

\textbf{Expansion history from GWTC-6.0.} Figure~\ref{fig:S_hz} shows the fractional uncertainty $\sigma_{H(z)}/H(z)$ from $z = 0$ to $1.1$ when $\Omega_{{\rm m},0}$, $w$, or $w_0$ and $w_a$ vary, with $b_{\rm out}$ and all $22$ population parameters marginalized and no external priors. In all three models and at all redshifts, cosmic-web completion gives the tightest constraint. The two uniform-completion curves nearly coincide, so uniform completion again gains almost nothing from DESI DR1. The gain peaks at $z = 0.1$ to $0.2$, where the well-localized O4c events lie. At $z = 0.1$, cosmic-web completion of dark sirens reaches $14.1\%$ in $\Lambda$CDM, $14.7\%$ in $w$CDM, and $14.6\%$ in CPL. These values are $4.6\%$ to $8.5\%$ tighter than uniform completion and $22.9\%$ to $27.1\%$ tighter than spectral sirens, and adding GW170817 gives $9.3\%$ to $9.5\%$. At $z = 1.0$ the gain over uniform completion falls to $1.1\%$ to $2.3\%$. The background parameters remain prior dominated, with $\Omega_{{\rm m},0} = 0.53 \pm 0.31$ in $\Lambda$CDM and $w = -1.53 \pm 0.99$ in $w$CDM. The LVK priors $w \in [-3, 0]$ and $w_0 + w_a < 0$ put most prior volume at $w < -1$. This suppresses dark energy at high redshift and narrows the envelope at $z = 1$ from $20.4\%$ in $\Lambda$CDM to $17.6\%$ in $w$CDM and $16.4\%$ in CPL for all methods alike.

\textbf{Robustness of the $H_0$ measurement.} At $b_{\rm out} = 0$, our cosmic-web log-likelihood matches uniform completion to within $4 \times 10^{-8}$. Reweighting the official \texttt{icarogw} and \texttt{gwcosmo} spectral-siren sample sets separately lowers the $68\%$ $H_0$ half-width from $10.78$ to $10.20~{\rm km}~{\rm s}^{-1}~{\rm Mpc}^{-1}$ and from $10.26$ to $9.69~{\rm km}~{\rm s}^{-1}~{\rm Mpc}^{-1}$, respectively. Splitting $b_{\rm out}$ into a low-redshift bias and a DESI LRG bias, each with a uniform prior on $[0, 3]$, gives $b_{{\rm low}\text{-}z} = 0.47^{+0.66}_{-0.37}$ and $H_0 = 70.36^{+11.50}_{-8.40}~{\rm km}~{\rm s}^{-1}~{\rm Mpc}^{-1}$. The LRG bias $b_{\rm LRG} = 1.51^{+1.02}_{-1.04}$ simply returns its prior, because no GWTC-6.0 event above $z = 0.4$ has $V_{90} < 10^6~{\rm Mpc}^3$. Weighting DESI galaxies in $\tilde{n}_{\rm cat}$ by their inverse fiber-assignment probability gives $H_0 = 70.34^{+11.69}_{-8.47}~{\rm km}~{\rm s}^{-1}~{\rm Mpc}^{-1}$ with sub-pixel weights and $70.50^{+11.81}_{-7.67}~{\rm km}~{\rm s}^{-1}~{\rm Mpc}^{-1}$ with full weights. Using DESI BGS in place of DES-Y6 in their $1{,}079~{\rm deg}^2$ overlap gives $70.36^{+11.73}_{-8.62}~{\rm km}~{\rm s}^{-1}~{\rm Mpc}^{-1}$. These choices move the median $H_0$ by at most $0.12~{\rm km}~{\rm s}^{-1}~{\rm Mpc}^{-1}$ and change the single-event likelihoods of the two DESI BGS events in Fig.~\ref{fig:gwtc6_golden} by less than $3\%$. With equal galaxy weights $\epsilon = 0$, the half-width falls from $11.26$ to $10.62~{\rm km}~{\rm s}^{-1}~{\rm Mpc}^{-1}$, a $5.7\%$ gain.

\textbf{Background parameters and weak lensing in forecasts.} In the $200$-realization host-mismatch test of Sec.~\ref{sec:S_data}, where true hosts follow $M_{\rm halo}^{0.8}$ under an $\epsilon = 1$ luminosity-weighted likelihood, cosmic-web completion infers $b_{\rm out} = 2.81 \pm 0.11$ and keeps $H_0$ calibrated with Kolmogorov-Smirnov $p = 0.51$. In one-year A\#-HLVKI forecasts without external priors, cosmic-web completion with the four-catalog combination and with a Stage-IV survey tightens $\sigma_{\Omega_{{\rm m},0}}$ in flat $\Lambda$CDM from $0.050$ under uniform completion to $0.030$ and $0.025$, reduces $\sigma_w$ in $w$CDM from $0.52$ to $0.26$ and $0.23$, and reduces $\sigma_{w_0}$ in CPL from $0.64$ to $0.32$ while raising the $(w_0, w_a)$ Figure of Merit from $1.64$ to $3.08$ and $3.16$. In one A\#-HLVKI realization with the Stage-IV survey, cosmic-web completion gives $0.95\%$ on $H_0$ when lensing is ignored and $1.19\%$ when $p(\kappa \mid z)$ is marginalized. Ignoring lensing would therefore overstate the precision by about $20\%$, while uniform completion changes only from $1.45\%$ to $1.51\%$. We marginalize over lensing in all forecasts.

\end{document}